\documentclass[aps,prl,reprint,superscriptaddress,nofootinbib,amsmath,amssymb]{revtex4-1}

\usepackage{graphicx}
\usepackage[colorlinks=true,linkcolor=blue,
     urlcolor=blue,
     citecolor=blue,]{hyperref}

\begin{document}

\title{Weighing Models with Gravitational Waves under Prior Uncertainty}

\author{Ziming Wang}
\email[Corresponding author: ]{zwang@pku.edu.cn}
\affiliation{Department of Astronomy, School of Physics, Peking University,
Beijing 100871, China}
\affiliation{Kavli Institute for Astronomy and Astrophysics, Peking University,
Beijing 100871, China}

\author{Junjie Zhao}
\affiliation{Institute for Gravitational Wave Astronomy, Henan Academy of
Sciences, Zhengzhou 450046, China}

\author{Lijing Shao}
\email[Corresponding author: ]{lshao@pku.edu.cn}
\affiliation{Kavli Institute for Astronomy and Astrophysics, Peking University,
Beijing 100871, China}
\affiliation{National Astronomical Observatories, Chinese Academy of Sciences,
Beijing 100101, China}

\begin{abstract}
In Bayesian model comparison, uncertainty in prior choice can confuse relative
model support even when parameter constraints are largely unaffected.  For the
first time, in the gravitational-wave data analysis we implement the fractional
Bayes factor (FBF), training priors with part of the likelihood and comparing
models with the rest.  Across prior-width scans in simulated and real GW231028
data, training at an effective signal-to-noise ratio near the detection
threshold reduces 100-fold Bayes-factor variations to within a factor of two.
At the same time, the FBF retains sensitivity to genuine deviations, waveform
mismatches, and shared-parameter volume effects.  Controlled analyses link the
volume effects to the modest support for modified energy-momentum dispersion in
GW231028, providing a model-level complement to posterior-based diagnostics. 
\end{abstract}

\maketitle
\textit{Introduction.}---Bayesian analysis is an important framework for
inferring physical models and their parameters from data~\cite{Trotta:2008qt,
Loredo:2012jm, Thrane:2018qnx}.  In gravitational-wave (GW) astronomy, it has
been widely used to measure the properties of compact
binaries~\cite{LIGOScientific:2025slb,LIGOScientific:2026wfs}, characterize
their populations~\cite{LIGOScientific:2025pvj,LIGOScientific:2026ctl}, and
probe the cosmic expansion~\cite{LIGOScientific:2017adf,LIGOScientific:2021aug}.
Bayes factor (BF), the ratio of model evidences, quantifies relative support for
competing  models~\cite{Thrane:2018qnx,Kass:1995loi}.  Its applications include
comparisons between neutron-star equations of
state~\cite{LIGOScientific:2019eut}, searches for higher-order radiation
modes~\cite{LIGOScientific:2020stg,LIGOScientific:2020zkf}, orbital
precession~\cite{Hannam:2021pit} and eccentricity~\cite{Gupte:2024jfe},
gravitational lensing~\cite{LIGOScientific:2023bwz}, and deviations from general
relativity (GR)~\cite{LIGOScientific:2026fcf,LIGOScientific:2026oim}.

However, as discussed in various
studies~\cite{Fishbach:2017zga,Zic:2022sxd,Gupte:2024jfe,LIGOScientific:2026fcf},
Bayesian model comparison is generally more sensitive to prior choices than
parameter estimation~\cite{Llorente:2023SafePriors,Loredo:2024Bayes}.  This is
particularly relevant to searches for additional physical effects, where limited
prior knowledge of certain parameters often motivates broad priors without
well-justified ranges.  Though different broad priors yield nearly identical
parameter posteriors, the corresponding BFs can differ by orders of magnitude or
even confuse the favored models~\cite{Llorente:2023SafePriors,Isi:2022cii}.

To address the vulnerability of BFs, astrophysicists turned to posterior-based
criteria~\cite{Isi:2021iql,Isi:2019asy,Isi:2022cii} or injection-calibrated 
tests~\cite{Li:2011cg,Agathos:2013upa}.  Another approach in statistics targets
prior sensitivity directly by training the initial priors on part of the data
and comparing models using the rest~\cite{Llorente:2023SafePriors,
Consonni:2018prior, Berger:2001Objective}.  Within each model, even a small
amount of training may concentrate different priors in similar regions and
thereby reduce the impact of prior uncertainty.  \citet{OHagan:1995FBF}
introduced the fractional Bayes factor (FBF), which implements training using a
fractional power of the likelihood with an exponent setting the training
strength.  The method requires neither a separate training subset nor
independent data points, facilitating its use in a wide range of problems.  In
this \textit{Letter} and its companion paper~\cite{fbf_companion_prd}, we apply
the FBF method to GW model comparison for the first time.  It can be computed
from the original sampling result at a negligible cost. In injection
tests, training at an effective signal-to-noise ratio (SNR) near the detection
threshold reduces the BF variation across prior widths from roughly 100-fold to
within a factor of two. 

We further analyze  public data of  the high-mass binary black hole (BBH) merger
GW231028\_153006 (hereafter, GW231028), for which the LIGO--Virgo--KAGRA (LVK)
Collaboration reported posterior departures from GR in waveform tests using the
Test Infrastructure for General Relativity (TIGER)
pipeline~\cite{Li:2011cg,Agathos:2013upa} and in modified dispersion relation
(MDR) tests~\cite{LIGOScientific:2026fcf}.  Our FBF echoes the posterior
findings in TIGER for the real data and for GR injections with matched and
mismatched waveforms.  In the MDR test, changing the upper bound of the
graviton-mass prior reverses the ordinary BF's preference, while the posterior
retains its pronounced peak away from zero.  The FBF remains near $4$ across the
same scan, indicating only modest support for MDR.  Further injection analyses
point to parameter-space volume effects as the underlying reason.  These results
show that the FBF robustly assesses relative model support under prior
uncertainty, providing a practical model-level measure for GW model comparison.

\begin{figure*}[t]
\centering
\includegraphics[width=0.9\textwidth]{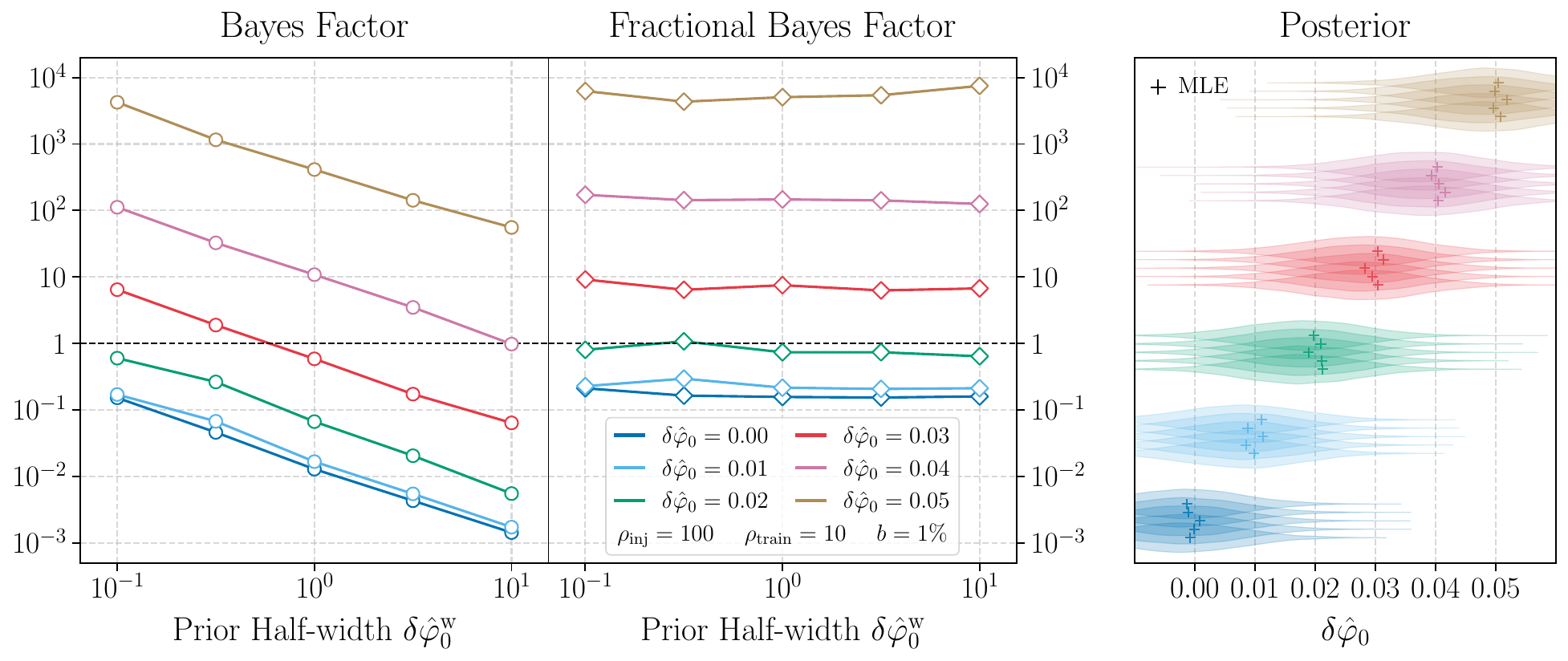}
\caption{For zero-noise injections, the left and center panels show BF and FBF
for the extended model relative to GR, and the right panel shows the marginal
posteriors for the deviation parameter $\delta\hat{\varphi}_0$. Colors indicate
the injected deviations. Each signal is analyzed using uniform priors with five
logarithmically spaced half-widths from $10^{-1}$ to $10^1$. In the right panel,
we offset the five posteriors vertically for clarity. Plus signs mark the
maximum-likelihood samples. BF and FBF uncertainties are below
$0.1\,\mathrm{dex}$ and are omitted here.}
\label{fig:dchi0 zn 001}
\end{figure*}

\textit{Fractional Bayes factor.}---Given data $d$ and a model $M$, Bayes'
theorem gives the posterior of the parameters $\boldsymbol{x}$,
\begin{equation}
\begin{aligned}
P(\boldsymbol{x}|d,M)
  &= \frac{L(d|\boldsymbol{x},M)\pi(\boldsymbol{x}|M)}{Z_M}\,,\\
Z_M
  &= \int L(d|\boldsymbol{x},M)\pi(\boldsymbol{x}|M)\mathrm{d}\boldsymbol{x}\,,
\end{aligned}
\end{equation}
where the evidence $Z_M$ is the likelihood $L(d|\boldsymbol{x},M)$ integrated
over the prior $\pi(\boldsymbol{x}|M)$.  In this work, we compare a model
$M_{\mathrm I}$ with parameters $\boldsymbol{\theta}$ to an extended one
$M_{\mathrm{II}}$ with parameters $\boldsymbol{\xi} =
\{\boldsymbol{\theta},\lambda\}$. Fixing $\lambda$ at a particular value
recovers $M_{\mathrm I}$. The ordinary BF is $B=Z_{\mathrm{II}}/Z_{\mathrm
I}$~\cite{Kass:1995loi}. For $B>1$, the data favor the extended model, and vice
versa for $B<1$.

\citet{OHagan:1995FBF} suggested that one first specifies a training fraction
$0<b<1$ and updates each model's prior with $L^b$,
\begin{equation}
    \label{eq:powered-evidence}
    \pi_M^{(b)}(\boldsymbol{x}|d)
      = \frac{L^b\pi}{Z_M(b)}\,,\qquad
    Z_M(b) = \int L^b\pi\,\mathrm{d}\boldsymbol{x}\,.
\end{equation}
The FBF is defined as the ratio of the two model evidences calculated with the
remaining likelihood factor $L^{1-b}$ and the respective trained
priors~\cite{OHagan:1995FBF},
\begin{equation}
    B^{\mathrm F}(b) := \frac{\displaystyle \int L^{1-b}\pi_{\mathrm{II}}^{(b)}\mathrm{d}\boldsymbol{\xi}}
                       {\displaystyle \int L^{1-b}\pi_{\mathrm I}^{(b)}\mathrm{d}\boldsymbol{\theta}}
                       = \frac{Z_{\mathrm{II}}(1)/Z_{\mathrm{II}}(b)}
                              {Z_{\mathrm I}(1)/Z_{\mathrm I}(b)}\,.
\end{equation}

It is intuitive that the FBF can mitigate the BF's prior sensitivity.  Consider
a uniform prior on $\lambda\in[-W,W]$, with all other priors held fixed and
taken to be the same in the two models.  Once the interval contains the region
contributing appreciably to the likelihood integral, widening it adds little to
the integral. In the posterior used for parameter estimation, the prior
normalization $1/(2W)$ cancels between $\pi$ and $Z_{\mathrm{II}}$, leaving the
posterior nearly unchanged.  In model comparison, however, $Z_{\mathrm{II}}$
retains this factor, so both $Z_{\mathrm{II}}$ and $B$ scale approximately as
$W^{-1}$ and a wider prior can tip the comparison in favor of $M_{\mathrm
I}$~\cite{Isi:2022cii}.  In the trained prior, the normalization factor likewise
cancels exactly, and the width $W$ only enters through the integration ends.  If
$L$ is sharply peaked, $L^b$ remains concentrated well within the prior bounds
even for a small $b$. Thus, different choices of $W$ yield similar trained
priors, so the subsequent evidence integrals and the resulting FBF are less
sensitive to the prior choice.  Here $b$ controls the allocation of likelihood
information between prior training and model comparison. As $b\to0$, training
vanishes and $B^{\mathrm F}(b)\to B$, whereas in the limit $b\to1$, no
information remains for comparison and $B^{\mathrm F}(b)\to1$.  In practice, $b$
should be kept as small as possible to retain information for comparison while
still function to suppress prior sensitivity~\cite{Berger:1996Intrinsic,
Conigliani:2000Sensitivity}.  In the companion paper~\cite{fbf_companion_prd},
we quantify the residual prior-width dependence and study how to choose $b$ for
signals of different strengths.

\textit{Controlled injections.}---Before using real data, we illustrate the FBF
using simulated BBH signals with prescribed deviations from GR.  We modify the
post-Newtonian (PN) inspiral phase by varying its Newtonian (0PN) coefficient
according to $\varphi_0=(1+\delta\hat{\varphi}_0)\varphi_0^{\mathrm{GR}}$, with
$\delta\hat{\varphi}_0=0$ recovering GR~\cite{Arun:2006yw,
LIGOScientific:2016lio, LIGOScientific:2026fcf}.  We inject signals with zero
noise at a network SNR of $\rho_{\mathrm{inj}}=100$.  For each signal, we place
a zero-centered uniform prior on $\delta\hat{\varphi}_0$, and vary its
half-width $\delta\hat{\varphi}_0^{\mathrm{w}}$.  We fix $b=1\%$, corresponding
to an effective training SNR of
$\rho_{\mathrm{train}}=\sqrt{b}\,\rho_{\mathrm{inj}}=10$.
See the companion paper~\cite{fbf_companion_prd} for more details.

As shown in Fig.~\ref{fig:dchi0 zn 001}, for each injected signal, the recovered
$\delta\hat{\varphi}_0$ posteriors are nearly identical across the five prior
widths, yet the ordinary BF decreases by roughly two orders of magnitude,
approximately as the ratio of the inverse prior half-widths. For an injected
deviation of $0.03$ (red curves), this scaling reverses the model preference,
with BF falling from about $6$ to $1/15$ as $\delta\hat{\varphi}_0^{\mathrm{w}}$
increases from $10^{-1}$ to $10^1$. By contrast, the FBF varies by less than a
factor of two across the same scan for all injections. In the
$\delta\hat{\varphi}_0 = 0.03$ case, the FBF ranges from about $6$ to $9$,
favoring the extended model throughout. At the same time, fractional training
preserves sensitivity to the injected deviation.  With an increasing deviation,
the recovered posterior shifts away from zero and the FBF moves from favoring GR
to favoring the extended model.

\textit{Application to GW231028.}---We now apply the FBF to the massive,
high-spin BBH merger GW231028, whose inferred source properties exhibit
significant waveform-modeling uncertainties~\cite{LIGOScientific:2025slb}.
In the LVK parameterized tests of GR, GW231028 shows posterior departures
from GR in both the TIGER and MDR tests; based on posterior comparisons
with GR injections, these departures were attributed primarily to waveform
systematics and prior effects, respectively~\cite{LIGOScientific:2026fcf}.
Here we evaluate both BF and FBF using the real data and
GR injections to quantify the corresponding model support.

While Fig.~\ref{fig:dchi0 zn 001} reports the FBF at a fixed $b=1\%$, we
calculate $B^{\mathrm F}(b)$ as a function of $b$ to trace its dependence on
training. Notably, since $L\mapsto L^b$ is strictly monotonic for $b>0$ and
preserves likelihood ordering in nested sampling, the powered evidence $Z_M(b)$
in Eq.~\eqref{eq:powered-evidence} can be obtained by reintegrating along the
saved $b=1$ trajectory at a negligible cost~\cite{Skilling:2006gxv,Hu:2023bzz}.
Therefore, directly from the nested-sampling output of the standard runs used to
compute the BFs and posteriors, we construct the continuous $B^{\mathrm F}(b)$
curves and their uncertainty bands (see Supplemental
Material~\cite{fbf_supplement} for implementation
details).\nocite{Speagle:2019ivv,Talbot:2025vth} Throughout our GW231028
analyses, we map $b$ to $\rho_{\mathrm{train}}=\rho_{\mathrm{ref}}\sqrt{b}$,
where $\rho_{\mathrm{ref}}\approx22.55$ is the optimal network SNR from the
\textsc{NRSur7dq4}~\cite{Varma:2019csw} maximum-likelihood GR waveform.

\begin{figure}[t]
\centering
\includegraphics[width=0.49\textwidth]{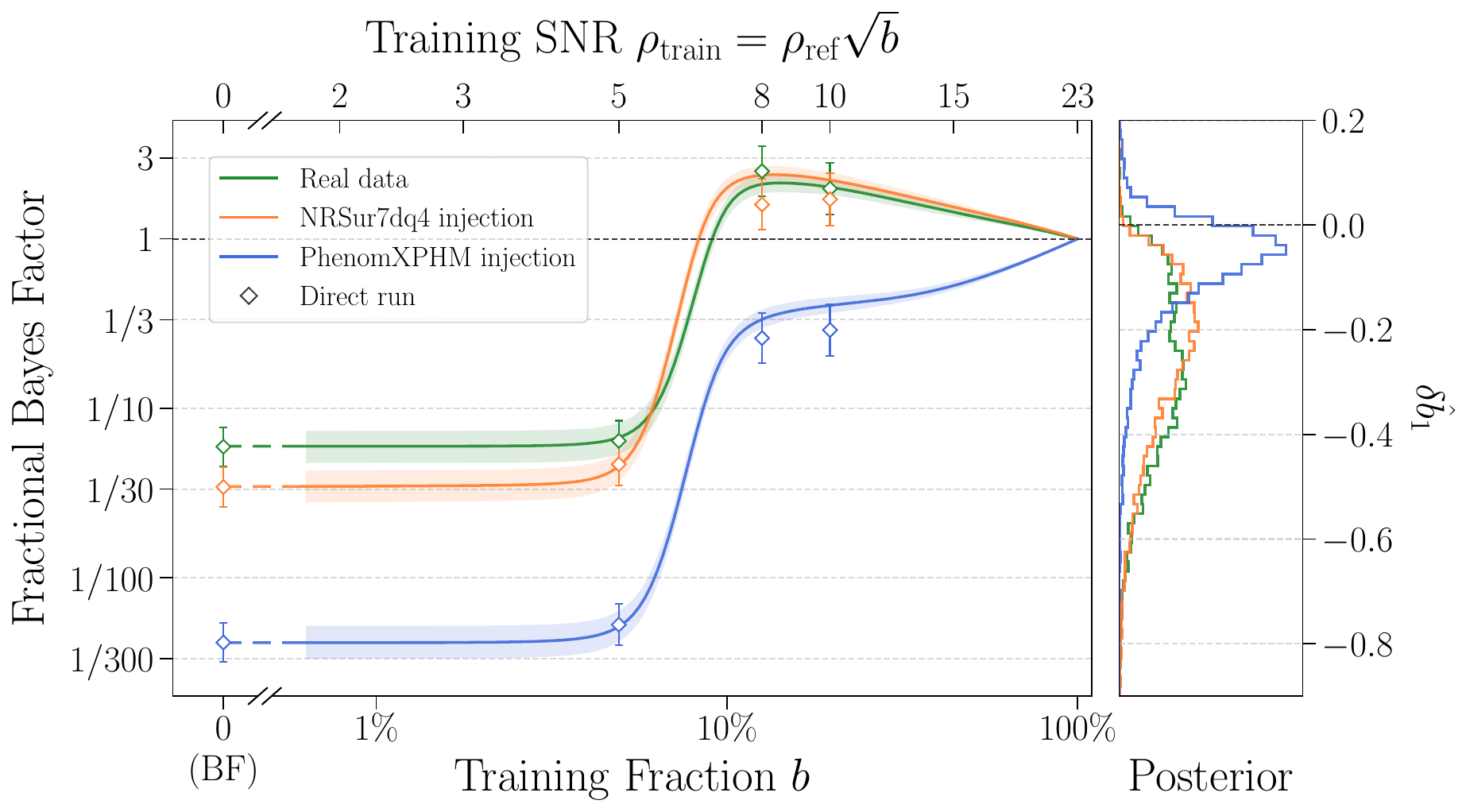}
\caption{TIGER test of $\delta\hat b_1$ for GW231028 and two zero-noise GR
injections generated with \textsc{NRSur7dq4} and \textsc{IMRPhenomXPHM}. All
data are analyzed with \textsc{IMRPhenomXPHM}, with a uniform prior of
$\delta\hat b_1 \in [-30, 30]$ in the extended model. The left panel shows BFs
at $b=0$ and continuous FBF curves as functions of $b$ (bottom axis) and
$\rho_{\mathrm{train}}=\rho_{\mathrm{ref}}\sqrt{b}$ (top axis). Shading denotes
the 68\% uncertainty from resampling the nested-sampling trajectories.  Diamonds
at $\rho_{\mathrm{train}}=5$, $8$, and $10$ mark direct FBF estimates from
independent powered-likelihood runs. The right panel shows the marginal
$\delta\hat b_1$ posteriors.}
\label{fig:gw231028 tiger}
\end{figure}

We first consider the TIGER intermediate-phase deviation parameter $\delta\hat
b_1$~\cite{Agathos:2013upa,Roy:2025gzv}, analyzing the real data and two
zero-noise GR injections generated with \textsc{NRSur7dq4} and
\textsc{IMRPhenomXPHM}~\cite{Pratten:2020ceb}, all recovered with
\textsc{IMRPhenomXPHM} under a uniform prior $\delta\hat b_1\in
[-30,30]$~\cite{LIGOScientific:2026fcf}. In Fig.~\ref{fig:gw231028 tiger}, we
show the resulting BF and FBF curves, as well as posteriors. We also perform
independent powered-likelihood runs at $\rho_{\mathrm{train}}=5$, $8$, and $10$,
and the resulting FBFs agree with the curves reconstructed from the
full-likelihood trajectories. In the right panel, the real data and mismatched
\textsc{NRSur7dq4} injection show similar negative shifts, with 90\% credible
intervals of $[-0.58,-0.04]$ and $[-0.58,-0.05]$, respectively, whereas the
matched \textsc{IMRPhenomXPHM} injection yields $[-0.32,0.03]$ and remains
compatible with zero. In the left panel, BFs are about $1/17$, $1/29$, and
$1/240$ for the real data and the mismatched and matched injections,
respectively. Although the matched injection yields a much smaller value, all
three BFs fall well below unity under this broad prior, favoring GR even in the
two cases with shifted posteriors.

Notably the FBF gives a pattern consistent with the posterior comparison.
Specifically, the FBF curves stay near their ordinary BF limits for
$\rho_{\mathrm{train}}\lesssim5$ and rise rapidly over
$\rho_{\mathrm{train}}=5\text{--}8$. The trained $\delta\hat b_1$ distributions
become concentrated near zero in this range (see Supplemental
Material~\cite{fbf_supplement}). Around $\rho_{\mathrm{train}}=8\text{--}10$,
where the curves vary slowly, the real data and mismatched injection give FBFs
of about $2$ and modestly favor the extended model, whereas the matched
injection gives about $1/3$ and still favors GR. With further training, the FBFs
gradually approach unity from opposite sides.  Thus, FBFs show at the model
level that a GR signal recovered with a mismatched waveform reproduces a modest
support for the extended model seen in real data.

\begin{figure}[t]
\centering
\includegraphics[width=0.49\textwidth]{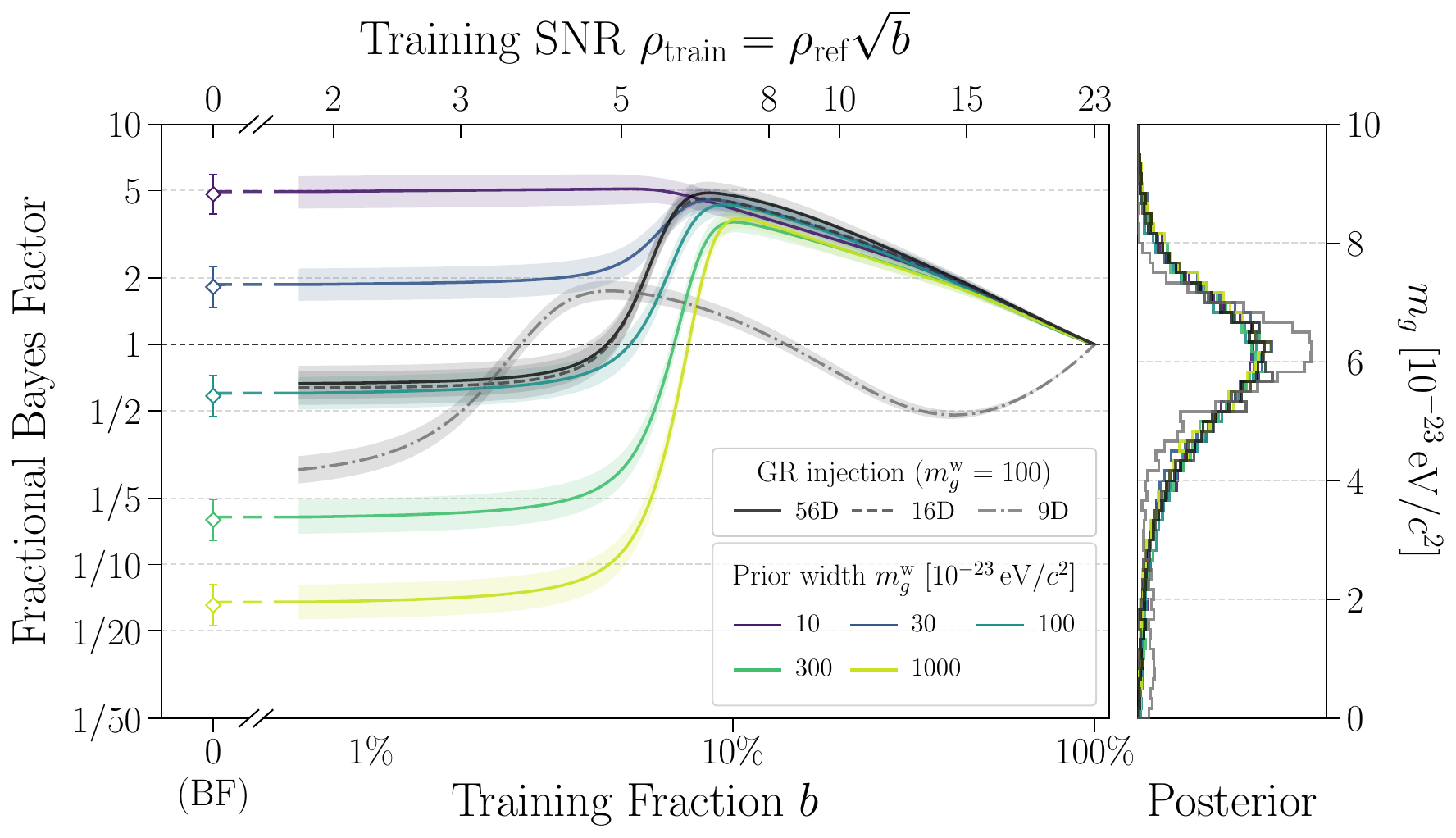}
\caption{MDR test of the graviton mass $m_g$ for GW231028 and matched zero-noise
GR injections, all analyzed with \textsc{NRSur7dq4}. Colors indicate the
real-data runs with five uniform prior widths $m_g^{\mathrm{w}}$ for
$m_g\in[0,m_g^{\mathrm{w}}]$, while gray curves show the GR controls for 56D,
16D, and 9D MDR recoveries with $m_g^{\mathrm{w}} =
100\times10^{-23}\,\mathrm{eV}/c^2$. The left panel shows ordinary BFs for the
real data at $b=0$ and continuous FBF curves at nonzero $b$.
Shading denotes the 68\% uncertainty from resampling the nested-sampling
trajectories. The right panel shows the marginal $m_g$ posteriors, with the GR
controls plotted in solid lines in the corresponding gray shades for clarity.}
\label{fig:gw231028 mdr}
\end{figure}

We next consider the massive-graviton MDR
test~\cite{Will:1997bb,Mirshekari:2011yq} and analyze the real data with
\textsc{NRSur7dq4}. Adopting a uniform prior on the graviton mass
$m_g\in[0,m_g^{\mathrm{w}}]$, we scan five upper bounds $m_g^{\mathrm{w}} \in
\left\{ 10, 30, 100, 300, 1000 \right\} \times10^{-23}\,\mathrm{eV}/c^2$. The
middle value is close to the cutoff scale of the LVK uniform $m_g$
prior~\cite{LIGOScientific:2026fcf}. In Fig.~\ref{fig:gw231028 mdr}, we show  BF
and FBF curves, and $m_g$ posteriors. Five posteriors are nearly identical and
peak near $6\times10^{-23}\,\mathrm{eV}/c^2$, consistent with the LVK results.
As $m_g^{\mathrm{w}}$ increases, the ordinary BF falls by nearly two orders of
magnitude, from $4.8$ to about $1/15$, reversing the preference from MDR to GR.
The five FBF curves, however, converge rapidly with training. At
$\rho_{\mathrm{train}}=8$, they span $3.4$--$4.0$, with differences comparable
to their sampling uncertainties. As in Fig.~\ref{fig:dchi0 zn 001}, fractional
training suppresses the prior-width dependence across the scan. At the same
time, an FBF near $4$ gives only modest support for MDR despite the pronounced
nonzero posterior peak.

To test whether the nonzero peak and modest MDR support indicate a genuine
deviation, we conduct matched zero-noise \textsc{NRSur7dq4} GR injection studies
in 56, 16, and 9 dimensions. The 56-dimensional (56D) recovery includes all 40
calibration parameters and 15 astrophysical parameters, plus $m_g$. The 16D
recovery fixes calibration parameters. The 9D recovery further fixes two spin
azimuths, distance, sky position, inclination, and polarization. For each
recovery, increasing $m_g^{\mathrm{w}}$ barely changes the posterior but
inversely scales the BF, while the FBFs converge to similar values at
$\rho_{\mathrm{train}}=8$. The gray curves in Fig.~\ref{fig:gw231028 mdr} show
the injection results for the representative upper bound
$m_g^{\mathrm{w}}=100\times10^{-23}\,\mathrm{eV}/c^2$. In the right panel, all
three posteriors peak near $6\times10^{-23}\,\mathrm{eV}/c^2$. The 56D and 16D
posteriors closely resemble the real-data posterior, whereas the 9D posterior
has a slightly more prominent peak and a higher density near zero. In the left panel,
however, at $\rho_{\mathrm{train}}=8$, the 56D and 16D FBFs are $4.3$ and $4.0$,
close to the real-data value, while 9D is nearly neutral with $1.1$.  The 56D
and 16D curves also track the corresponding real-data curve.  The 9D curve has a
distinct shape and dips below unity with stronger training.  These trends hold
across all five upper bounds
(see Supplemental Material~\cite{fbf_supplement}).

Compared with similar $m_g$ posteriors across the three GR controls, the FBF
clearly points to a prior-volume origin for the modest MDR support in GW231028.
Since the likelihood is maximized at GR in the controls, the FBF preference must
come from prior weighting in the evidence integral. Fixing the 40 calibration
parameters from 56D to 16D barely changes the FBF, ruling out calibration as the
main cause. By contrast, further fixing seven astrophysical parameters from 16D
to 9D preserves the posterior peak but lowers the FBF to near unity, showing
that marginalizing over these parameters produces the original support near $4$.
Previously, the LVK attributed the posterior departure from GR to prior effects
by comparing local prior densities at the maximum-posterior and injected
points~\cite{LIGOScientific:2026fcf}.  In our 16D controlled analysis, this
ratio is below $1.2$, yet the nonzero peak and FBF near $4$ persist, further
indicating prior-volume effects rather than the large differences in local prior
density. Fractional training suppresses the prior-range effects of
$m_g^{\mathrm{w}}$ while retaining the effects of marginalizing over the
astrophysical parameters, and thus the FBF helps identify the real mechanism
behind this support in the LVK GW231028 results at the model level.

\textit{Discussion.}---In GW model comparison, when an additional parameter
lacks a physically justified prior range, different range choices can
significantly affect the BF and even reverse model preference despite stable
posteriors. Our controlled injections and GW231028 real-data analyses show that
fractional training of priors substantially reduces this dependence while
retaining sensitivity to genuine deviations, waveform mismatch, and prior-volume
effects of other model-shared parameters. Therefore, the FBF provides a robust
model-level measure, complementing parameter posteriors in interpreting relative
model support and its origin.

Across our tests, training at an effective SNR near the detection threshold,
$\rho_{\mathrm{train}}\sim 8\text{--}10$, already markedly reduces prior-range
sensitivity and provides a solid reference. Our companion
paper~\cite{fbf_companion_prd} further provides SNR-dependent strategies for
choosing $b$. The FBF can be computed from standard nested-sampling output at a
negligible cost, enabling routinely reporting at a chosen training strength and
checks of training dependence when necessary. This range robustness and low
computational cost make the FBF well suited to automated LVK catalog workflows
such as Asimov~\cite{Williams:2022pgn}, where prior ranges are often configured
from templates or preliminary analyses.  As the numbers of events and competing
models grow, detailed follow-up for every event is increasingly impractical, and
reporting the FBF alongside the ordinary BF becomes particularly valuable. In
addition to nested sampling, the FBF can be evaluated at little extra cost from
existing parallel-tempered Markov-chain Monte Carlo output via thermodynamic
integration, with $b$ corresponding to the inverse
temperature~\cite{Karnesis:2023ras}. Dedicated implementations will be given in
Ref.~\cite{Zhao:FBFInPreparation}.

Beyond these GR tests, the FBF can be extended to searches for additional
physical effects such as subdominant ringdown modes, orbital eccentricity, and
environmental effects~\cite{Isi:2021iql,Gupte:2024jfe,Garg:2024oeu}.
Prior-volume issues also arise in analyses of overlapping
signals~\cite{Hu:2025lhv} and will be especially relevant to global fits in
future detectors, where adding or removing candidate signals changes the
dimensionality of parameter space~\cite{Littenberg:2020bxy}.  The FBF is not
restricted to nested models, allowing comparisons of competing
gravitational-lens or population models~\cite{Wright:2021cbn,
LIGOScientific:2025pvj, LIGOScientific:2026ctl}, while multi-event hierarchical
analyses motivate training strategies tailored to unequal information across
events~\cite{DeSantis:2001ConsistentFBF}.  We expect the FBF to become a routine
tool for weighing competing physical models under prior uncertainty for current
and future GW observations.

\begin{acknowledgments}
This work is supported by the National Natural Science Foundation of China
(123B2043, 12573042, 12405052), the Beijing Natural Science Foundation
(1242018), the Max Planck Partner Group Program funded by the Max Planck
Society, and the High-performance Computing Platform of Peking University.  J.Z.
is supported by the Fund of Henan Academy of Sciences (241841220, 20252345002,
20260645001).  We thank the LIGO Scientific Collaboration, the Virgo
Collaboration, and KAGRA for making the strain data for GW231028\_153006
publicly available through the Gravitational Wave Open Science Center.
\end{acknowledgments}

\bibliography{refs}

\end{document}


\title{Supplemental Material for\\
``Weighing Models with Gravitational Waves under Prior Uncertainty''}

\author{Ziming Wang}
\author{Junjie Zhao}
\author{Lijing Shao}
\noaffiliation

\maketitle

\section*{S1. Sampling setup}

For GW231028 and the corresponding zero-noise injections, we analyze 8-s
strain segments from the LIGO Hanford and Livingston detectors, sampled at
1024 Hz, and evaluate the likelihood over 20--448 Hz. We run
\textsc{dynesty}~\cite{Speagle:2019ivv} with 1000 live points for TIGER
and 1500 for the modified dispersion relation (MDR) test, matching the
live-point counts of the corresponding LVK analyses~\cite{LIGOScientific:2026fcf}.
Within each comparison, the two models use the same priors on their shared
parameters. We adopt the window normalization used in \textsc{bilby}
2.6~\cite{Talbot:2025vth}. For the MDR zero-noise runs performed with an
earlier version, we recompute the evidences along the saved trajectories
using the window-corrected log likelihoods and reweight the posterior
samples by the ratio of the corrected to the original likelihood.

\section*{S2. Fractional Bayes factors from nested-sampling trajectories}

For each model $M$, let $L_i$ be the likelihood at the $i$-th sample of the
ordinary ($b=1$) run and $X_i$ the prior mass at likelihoods above
$L_i$~\cite{Skilling:2006gxv}. Raising $L$ to a positive power $b$
preserves this ordering~\cite{Hu:2023bzz}, so we can integrate $L^b$ over
the same prior-volume intervals to obtain the powered evidence,
\begin{equation}
  Z_M(b) = \int_0^1 L_M(X)^b\,\mathrm{d}X
  \simeq \sum_i \frac{L_{i-1}^{\,b}+L_i^{\,b}}{2}\,(X_{i-1}-X_i)\,.
  \label{eq:sm-quadrature}
\end{equation}
The sum includes the final live points, with $X_0=1$ and $L_0=0$ at the
outer edge of the first interval. At $b=1$, applying
Eq.~\eqref{eq:sm-quadrature} to the likelihoods stored in the original
run reproduces the log evidence reported by \textsc{dynesty}.
Dividing the ordinary Bayes factor (BF) by the powered evidence ratio
$Z_{\mathrm{II}}(b)/Z_{\mathrm{I}}(b)$ for the extended model relative to GR
gives the continuous fractional Bayes factor (FBF) curves in Figs.~2 and~3
of the main text and in Fig.~\ref{fig:sm-mdr}.

To obtain the uncertainty bands, we bootstrap the live-point strands of each
ordinary run 1024 times. Within each realization we evaluate
Eq.~\eqref{eq:sm-quadrature} on the same resampled trajectory for all $b$,
including $b=1$, and then combine the evidences of the two models.
For each MDR data set, the five mass prior bounds share the same resampled
GR trajectory. The bands span the 16th to 84th percentiles of the FBF
at each $b$.

For each TIGER data set, we run both models independently at training
signal-to-noise ratios (SNRs) $\rho_{\mathrm{train}}=5$, 8, and 10.
To obtain the nine diamonds at nonzero $b$ in Fig.~2 of the main text,
we divide the ordinary ($b=1$) BF used for each curve by the evidence
ratio from the corresponding powered runs. The error bars on the ordinary
BF points at $b=0$ and on the direct FBF diamonds span $\pm1\sigma$ in log
space. We add the \textsc{dynesty} log-evidence errors in quadrature, using
two terms for an ordinary BF and four for a direct FBF.

\section*{S3. Trained distributions in the TIGER test}

\begin{figure}[t]
\centering
\includegraphics[width=0.7\linewidth]{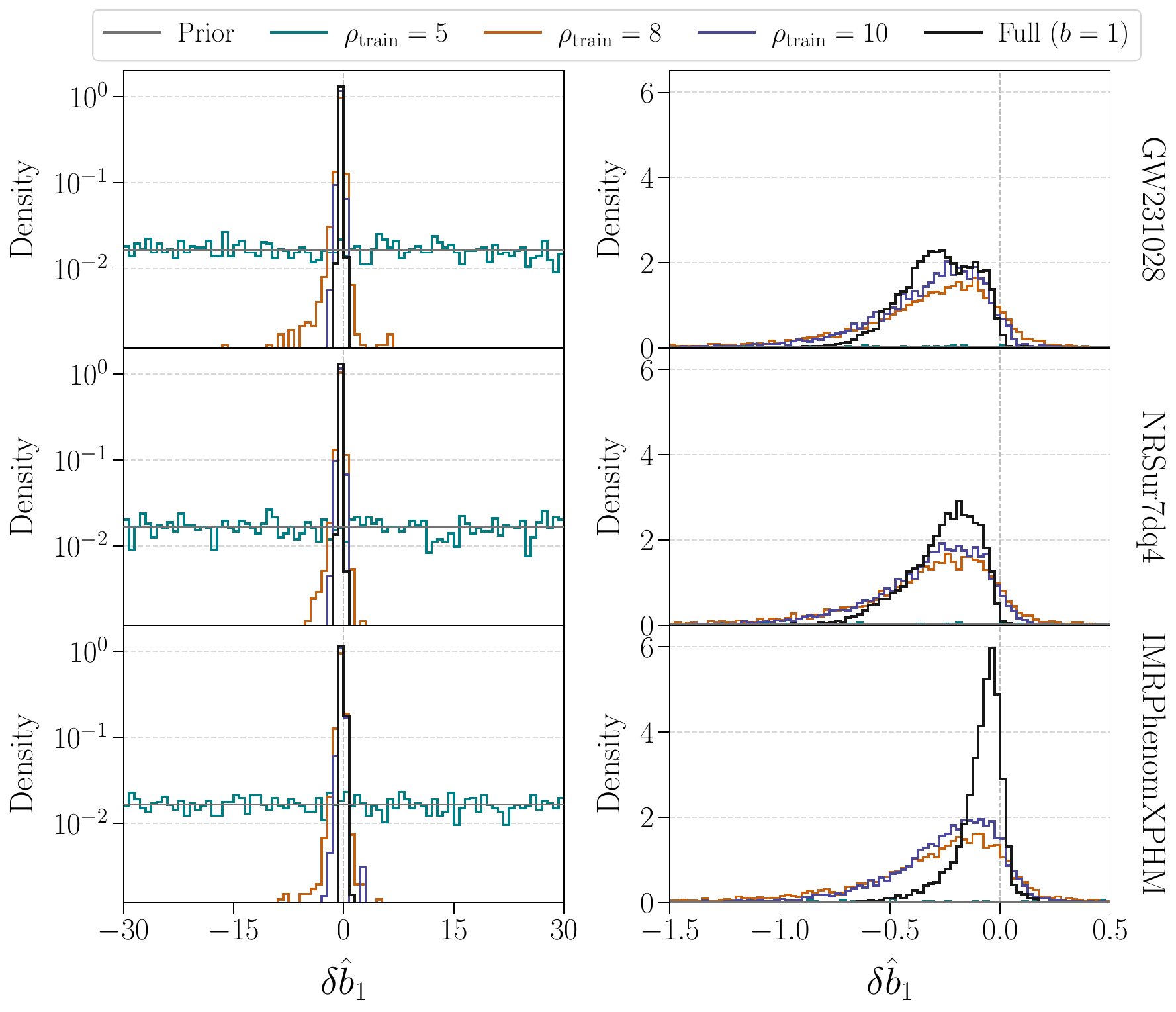}
\caption{Marginal distributions of $\delta\hat b_1$ for GW231028 (top),
the mismatched \textsc{NRSur7dq4} GR injection (middle), and the matched
\textsc{IMRPhenomXPHM} GR injection (bottom). Each row shows the initial
prior, the trained distributions from direct powered-likelihood runs at
$\rho_{\mathrm{train}}=5$, 8, and 10, and the posterior at $b=1$. The left
column spans the full prior range on a logarithmic density scale. The right
column uses finer bins and a linear density scale to show the region around
zero. Both columns use the equal-weight posterior samples saved by
\textsc{bilby}, with densities normalized over the full prior range.}
\label{fig:sm-tiger}
\end{figure}

Figure~\ref{fig:sm-tiger} shows how training changes the marginal
distribution of the TIGER phase deviation $\delta\hat b_1$. The two
zero-noise GR injections use the maximum-likelihood source parameters
from the respective \textsc{NRSur7dq4} and \textsc{IMRPhenomXPHM} GR
analyses of GW231028. We analyze all three data sets with \textsc{IMRPhenomXPHM}.
To quantify the concentration near zero, we estimate the probability that
$|\delta\hat b_1|<1$ from the fraction of equal-weight samples in this
interval. The uniform prior on $[-30,30]$ assigns $3.3\%$
probability to this interval. At $\rho_{\mathrm{train}}=5$, the probabilities
for the three data sets remain close to the prior value, ranging from
$2.6\%$ to $4.1\%$. By $\rho_{\mathrm{train}}=8$, they reach
$89.1\%$--$92.5\%$, compared with about $99.9\%$ in each full-likelihood
posterior.

\newpage
\section*{S4. Graviton-mass prior bounds in the matched GR controls}

\begin{figure}[!ht]
\centering
\includegraphics[width=\linewidth,height=0.76\textheight,keepaspectratio]{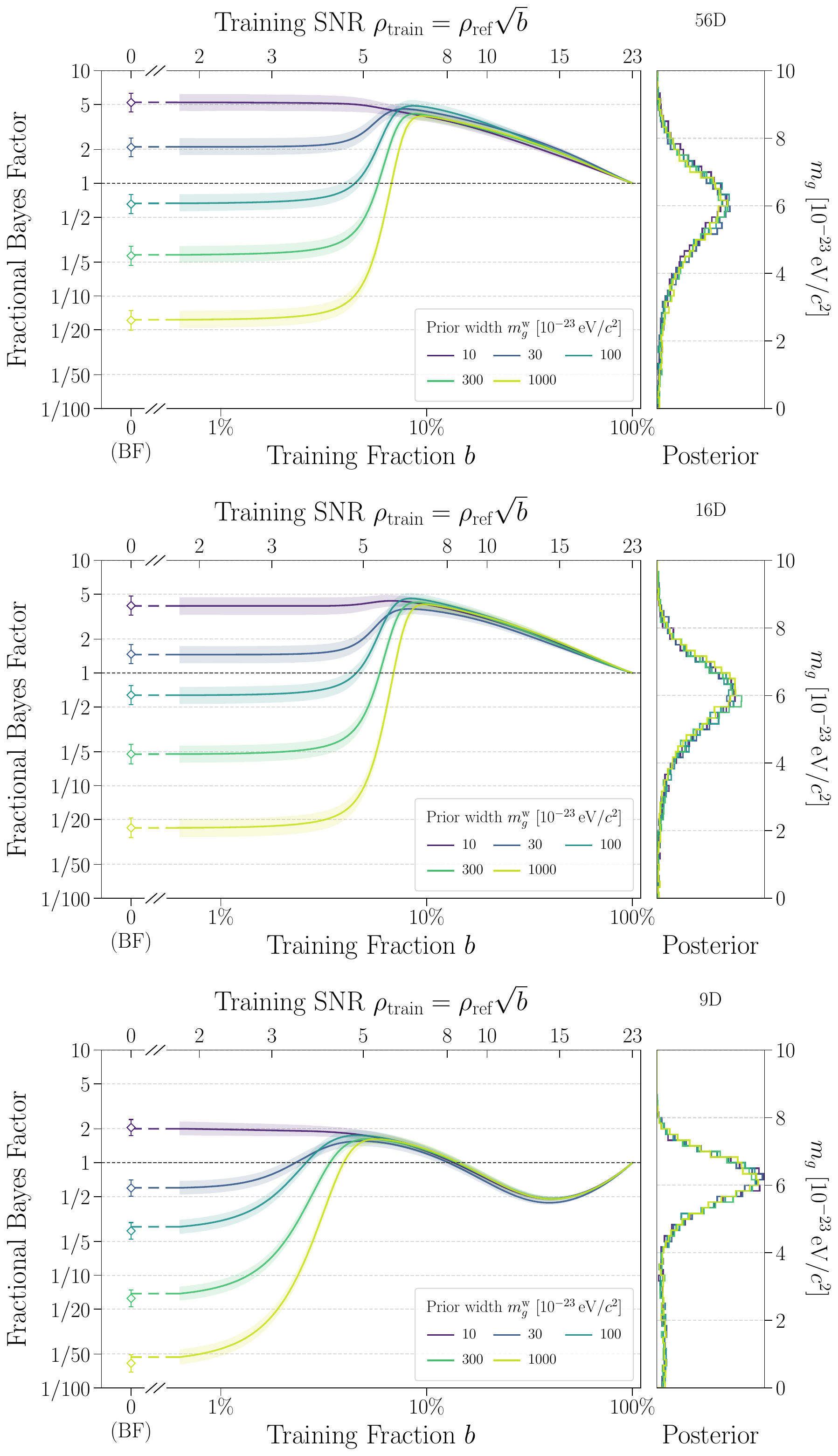}
\caption{As in Fig.~3 of the main text, the left panels show the ordinary BF
at $b=0$ and the FBF as a function of $b$, and the right panels show the
marginal graviton-mass posteriors. From top to bottom, the rows show the
56D, 16D, and 9D recoveries of the same matched GR injection. Colors
indicate the upper bound $m_g^{\mathrm{w}}$ of the uniform prior on
$m_g\in[0,m_g^{\mathrm{w}}]$, taking values of 10, 30, 100, 300, and
1000 in units of $10^{-23}\,\mathrm{eV}/c^2$. The upper axes show the
training SNR $\rho_{\mathrm{train}}=\rho_{\mathrm{ref}}\sqrt b$, with
$\rho_{\mathrm{ref}}\approx22.55$. At $b=0$, the error bars give the
propagated $1\sigma$ uncertainties in the ordinary log BFs, plotted on the
BF scale. Shading denotes the pointwise $68\%$ resampling bands.}
\label{fig:sm-mdr}
\end{figure}

Figure~\ref{fig:sm-mdr} extends the three matched GR controls in Fig.~3 of
the main text to all five upper bounds $m_g^{\mathrm{w}}$ on the uniform
graviton-mass prior. All three recoveries use the same zero-noise
\textsc{NRSur7dq4} GR signal, generated with the source parameters from
the LVK MDR release~\cite{LIGOScientific:2026fcf} and unit calibration
response. The 56D
recovery varies 15 astrophysical parameters, 40 calibration parameters,
and $m_g$. The 16D recovery fixes all 40 calibration offsets to zero.
Our 16D recovery and the LVK \textsc{NRSur7dq4} injection analysis use the
same priors on all 15 astrophysical parameters and both sample the effective
graviton mass. LVK used a uniform prior on the effective mass and reweighted
the posterior samples to a uniform prior on the physical mass $m_g$. We
impose the uniform prior on $m_g$ directly during sampling.
The 9D recovery further fixes the two spin azimuths,
luminosity distance, sky position, inclination, and polarization at their
injected values. The remaining free parameters are the chirp mass, mass
ratio, two spin magnitudes, two spin tilts, coalescence phase, arrival time
at Livingston, and graviton mass. In each comparison, the GR model has the
same astrophysical and calibration parameters, with $m_g$ fixed to zero.

Within each recovery, the five mass posteriors have nearly the same shape,
while the ordinary BF decreases with increasing $m_g^{\mathrm{w}}$. For example, in the
16D analysis, the ordinary BF falls from $3.96$ to $0.042$ as the prior upper bound
increases from $10$ to $1000$ in units of $10^{-23}\,\mathrm{eV}/c^2$.
At $\rho_{\mathrm{train}}=8$, the FBFs across the same five upper bounds
span $3.58$--$4.34$ in 56D, $3.41$--$4.02$ in 16D, and $1.01$--$1.11$
in 9D.

For the local prior-density comparison in the main text, we use the 16D
run with $m_g^{\mathrm{w}}=100\times10^{-23}\,\mathrm{eV}/c^2$. We select
the saved posterior sample with the highest joint posterior density under
the window-corrected likelihood. In the same sampling coordinates used
for these 16 parameters in the LVK analysis~\cite[Appendix~C]{LIGOScientific:2026fcf},
the prior density at this sample is $1.15$ times that at the injected GR
parameters.

\clearpage
\setlength{\intextsep}{6pt}

\renewcommand{\bibsection}{\centerline{\small\bfseries References}}
\bibliography{refs}